\documentclass{article} 
\usepackage{iclr2027_conference,times}

\usepackage{bm}

\usepackage{hyperref}
\usepackage{url}

\usepackage{amsmath, amssymb}
\usepackage{booktabs}
\usepackage{enumitem}
\usepackage{hyperref}
\usepackage[ruled,vlined]{algorithm2e}
\usepackage{booktabs}
\usepackage{multirow}
\usepackage{graphicx}
\usepackage{wrapfig}
\usepackage{wrapfig}

\usepackage{wrapfig}
\usepackage{subcaption}

\usepackage{xcolor}
\usepackage{soul}

\newcommand{\MMD}{\mathrm{MMD}}

\newif\ifcameraready
\camerareadytrue 

\ifcameraready
    \DeclareRobustCommand{\rb}[1]{#1}
\else
    \DeclareRobustCommand{\rb}[1]{%
        \begingroup
        \sethlcolor{lightblue}%
        \hl{#1}%
        \endgroup
    }
\fi

\soulregister\cite7
\soulregister\ref7
\soulregister\eqref7
\soulregister\textbf7

\SetAlgoSkip{}
\newif\ifshowannotations
\showannotationstrue   

\ifshowannotations
  \newcommand{\dk}[1]{\textcolor{blue}{[DJ: #1]}}
  \newcommand{\jm}[1]{\textcolor{red}{[JM: #1]}}
  \newcommand{\gz}[1]{\textcolor{cyan}{[GZ: #1]}}
\else
  \newcommand{\dk}[1]{}
  \newcommand{\jm}[1]{}
  \newcommand{\gz}[1]{}
\fi

\newcommand{\aref}[1]{Appendix~\ref{#1}}
\newcommand{\sref}[1]{Section~\ref{#1}}
\newcommand{\fref}[1]{Fig.~\ref{#1}}
\newcommand{\tref}[1]{Table~\ref{#1}}

\title{MusicMorpher: Music Morphing \\ via Style Tokens}

\author{
Jay Mahajan$^{1}$
\hspace{10px}
Dongjun Kim$^{2}$
\hspace{10px}
Ge Zhu$^{2}$
\hspace{10px}
Juan-Pablo Caceres$^{2}$
\AND
Alexander Schwing$^{1}$
\hspace{10px}
Nicholas J. Bryan$^{2}$
\hspace{10px} \AND
{\normalfont
$^{1}$ University of Illinois Urbana-Champaign
\qquad
$^{2}$ Adobe
}
}

\iclrfinalcopy 
\begin{document}
\maketitle
\fancyhead{}
\renewcommand{\headrulewidth}{0pt}


\begin{abstract}
Continuous-strength instruction editing lets users specify what to change and by how much.
Such methods provide this control for images, but remain underdeveloped for music because they require source-target examples or morph paths for supervision, which are hard to obtain.
For example, image-based Kontinuous Kontext derives such trajectories from FreeMorph outputs, but requires post-filtering since interpolating zero-noise latents is non-smooth.
We find image-based methods transfer poorly to music: they can act akin to a volume slider and ignore musical traits like tempo and beat alignment.
We therefore identify music morphing, rather than editor fine-tuning, as the upstream bottleneck.
We introduce MusicMorpher, a music morphing method that generates instruction-conditioned morph paths between a source and target.
We do so by learning a per-song style token, applied through modulation so that it shifts global style without touching temporal structure, and interpolating it together with each song's inverted structural latent, each in its own space. 
At inference, we tempo- and beat-align songs before style-token computation to prevent rhythmic discontinuities.
We compare MusicMorpher against SDEdit, RF-Inversion, FreeMorph, FlowMorph, and MorphFader on morph quality and smoothness across varying rhythmic alignment, introducing trajectory-level measures absent from prior single-sample metrics.
Results show our method produces higher-quality, smoother morphs, and, without supervised instruct-edit training, extends to continuous-strength semantic edits reaching quality-alignment trade-offs beyond baseline sweeps; our analyses explain prior methods' inconsistent results. Examples at \url{https://music-morpher.github.io/}.
\end{abstract}
\section{Introduction}
Recent advances in generative models have established instruction-based editing, which directly modifies the semantic attributes of content via natural language, as a new editing interface across images, audio, and music. Music is an especially demanding setting for this interface: it is experienced as a continuous temporal signal, so an edit must remain coherent throughout the piece rather than merely plausible at any single moment, a constraint that motivates our focus on music in this work. However, existing work has largely focused on specifying \textit{what} should change, without treating \textit{how strongly} an instruction should be applied as an explicit control axis. Recent studies have introduced continuous-strength editing~\citep{parihar2026kontinuous, wolf2026continuous, zarei2026slideredit}, which conditions on strength to enable continuous control over the transition from source to fully edited target. This axis, however, exposes an upstream problem: a strength value is only meaningful if it maps to a \rb{perceptually acceptable data point} along a source-to-target trajectory, which first requires constructing a meaningful intermediate target between the two endpoints.

In the image domain, this intermediate morph path supervision is typically obtained via a three-stage pipeline: an instruction-driven editor produces a full-strength target from the source, an off-the-shelf morphing model~\citep{cao2025freemorph, zheng2026flowmorph, zhang2024diffmorpher, yang2024impus} synthesizes intermediate-strength samples toward it, and a continuous-strength editor is fine-tuned on the result. The first stage rests on a mature instruction-editing literature and the third is downstream of the first two, leaving the middle stage, the morphing trajectory itself, as the least explored and, as we argue below, the bottleneck of the pipeline. This bottleneck is far more severe for music: an intermediate image need only appear visually plausible between its two endpoints, whereas music is perceived sequentially, so any discontinuity in beat, tempo, or timbre is immediately audible as a structural breakdown rather than a subtle interpolation artifact.

Existing continuous-control methods for music do not resolve this problem either, as we detail in~\sref{sec:related}. We therefore treat music morphing  as a self-contained upstream problem, deliberately separated from training a downstream continuous-strength instruct-editor (out of scope).

\begin{figure}[t!]
    \centering
\label{inference}\includegraphics[width=\linewidth]{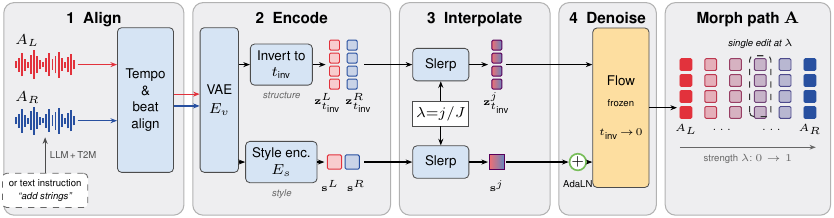}
    \caption{
    \rb{\textbf{Inference.}} \rb{Endpoints are aligned (1), encoded into a structural latent $\mathbf{z}_{t_\text{inv}}$ and a style token $\mathbf{s}$ (2), each slerped by $\lambda$ (3), and denoised by the frozen flow model with $\mathbf{s}$ applied via AdaLN (4), yielding a morph path or a single edit.}
     \label{fig:inference}}
    \vspace{-0.5em}
\end{figure}

To this end, we introduce MusicMorpher, a new music morphing method that generates continuous-strength instruction-conditioned morphing without supervised instruct-edit training, as shown in~\fref{fig:inference}. We learn a style token that carries a reference's global style; because it enters through modulation and is position-invariant, it can shift overall character but cannot encode temporal structure, which we leave to the latent.
To morph between two songs at inference time, we (1) tempo- and beat-align each song to prevent rhythmic discontinuities, (2) compute and interpolate per-song style tokens to embody a new song \textit{style}, (3) invert each song to obtain initial noise latents embodying \textit{structure}, and (4) run flow sampling under the interpolated style-token conditioning while interpolating the noise latents at a high-noise level $t_{\text{inv}}$, all without inference-time optimization or attention-level intervention. \rb{Given only a source and a free-form text instruction, we first generate the target from an LLM-rewritten prompt, so intermediate points act as continuous-strength edits.}

We evaluate against SDEdit~\citep{meng2022sdedit}, RF-Inversion~\citep{rout2025semantic}, FreeMorph~\citep{cao2025freemorph}, and FlowMorph~\citep{zheng2026flowmorph} on morph quality, morph smoothness, and semantic editing. We also propose Morph Path Smoothness (MPS), since prior first-order smoothness metrics correlate poorly with human preference on trajectories. 
Results show our method achieves both better quality (lower FAD$_\text{sum}$) and better structural smoothness (lower MPS) than baselines on every condition and embedding backbone. This indicates that morphing is itself an important upstream problem for continuous-strength music editing, and that MusicMorpher can serve as a \rb{primitive for it that requires no additional training or per-morph optimization at inference.}

To summarize, our contributions are as follows:
\begin{itemize}[noitemsep]
\item We introduce MusicMorpher, which generates semantically and structurally coherent music morphs by independently interpolating a semantic style token and structural latents.
\item We propose Morph Path Smoothness (MPS), a metric quantifying how monotonically and linearly each intermediate sample moves away from the left endpoint in embedding space.
\item We show MusicMorpher outperforms adapted image-morphing baselines in quality, semantic alignment, and smoothness across all evaluated conditions.
\end{itemize}
\section{Related Works}\label{sec:related}

\subsection{Continuous-Strength Editing and Morphing-Based Supervision}
A related line of work learns continuous attribute directions or sliders in GANs and diffusion models~\citep{harkonen2020ganspace,ZhuangICLR2021,gandikota2024concept,gandikota2025sliderspace,baumann2025continuous,ye2026all,zarei2026slideredit,chiu2026text,liu2026tokendial}. We build most directly on Kontinuous Kontext~\citep{parihar2026kontinuous}, which instantiates the three-stage pipeline described above with Flux Kontext as the instruction-driven editor, drawn from a mature instruction-editing literature~\citep{brooks2023instructpix2pix,zhang2023magicbrush,fu2024guiding,huang2024smartedit,geng2024instructdiffusion,kumari2025learning,wu2025qwen,labs2025flux,liu2025step1x,wu2026omnigen2}, and FreeMorph as the morphing stage. Kontinuous Kontext itself notes that FreeMorph's~\citep{cao2025freemorph} latent space is not semantically smooth, producing artifacts and abrupt transitions as an unrobust inference-time heuristic.

\subsection{Image Morphing}
Image morphing, the most direct ancestor of our work, synthesizes intermediate states between a source and a target atop a training-free line of inversion and attention-control editing~\citep{meng2022sdedit,hertz2023prompt,kulikov2025flowedit,zhang2024diffmorpher,yang2024impus}. We adopt two recent methods as baselines. FreeMorph~\citep{cao2025freemorph} encodes the inputs into VAE space, spherically interpolates the clean latents at $t=0$, and only then inverts and injects guidance by aggregating the endpoints' key and value features into self-attention under a step-dependent schedule, preserving identity and transition directionality; applied to audio, however, the approximate linearity of audio VAE latents~\citep{bralios2025latent, koops2026geometry} means this interpolation step simply mixes the two unrelated songs. FlowMorph~\citep{zheng2026flowmorph} instead reparameterizes each latent neighborhood into a shape offset and a one-step semantic vector, optimizes them separately per input, and interpolates the offsets linearly and the vectors spherically, assuming a shared spatial coordinate system between inputs (layout alignment and a depth-conditioned backbone). Both methods thus assume content perceived in parallel over shared spatial coordinates; music, perceived sequentially, exposes discontinuities in beat, tempo, or timbre as audible structural breakdowns, and no shared coordinate system exists between temporally unaligned tracks, so primitives such as linear offset mixing or position-indexed attention blending lose meaning on the temporal axis and yield audio unreliable as training supervision.

\subsection{\rb{Continuous Control and Morphing for Music}}

\rb{Existing continuous-control methods for music traverse a pre-defined or learned axis via activation steering, sparse-autoencoder concept manipulation, inference-time intervention, or training-free sliders}~\citep{singh2026discovering,zhao2026steering,koo2025smitin,ezra2025freesliders}; \rb{our morph path is instead defined by a source and a target, which may be generated from a free-form text instruction in}~\sref{sec:beat-align}. \rb{Unlike images, semantic morphing in music is not as heavily explored. SoundMorpher}~\citep{niu2024soundmorpher} \rb{follows a similar procedure to IMPUS}~\citep{yang2024impus}, \rb{where the method encodes the inputs into VAE spaces, inverts, trains a per-morph LoRA}~\citep{hu2022lora}, \rb{and performs binary search to obtain perceptually uniform samples. MorphFader}~\citep{kamath2025morphfader} \rb{takes the two endpoints' text prompts, caches their keys, values, and queries, and simply interpolates these to obtain intermediate samples. Both works adopt similar paradigms to the image morphing methods, but do not account for musical attributes such as tempo and beat. We adopt MorphFader as a baseline since, like ours, it needs no per-morph training.} 

\rb{Classic audio morphing interpolates explicit signal models, such as spectral envelopes and sinusoidal partials, often with time warping between sounds}~\citep{slaney1996automatic,caetano2013musical}\rb{; these methods target isolated notes or short sounds with corresponding partials and do not extend to semantic attributes of full polyphonic mixes. Music style and timbre transfer instead maps an input onto a target style or timbre, using autoencoders}~\citep{cifka2021selfsupervised}\rb{, translation networks}~\citep{alinoori2022musicstar}\rb{, diffusion models}~\citep{comanducci2023timbre,baoueb2024wavetransfer}\rb{, time-varying inversion}~\citep{li2024music}\rb{, or audio-conditioned generation}~\citep{rouard2024audio}\rb{. These methods produce a single transformation, whereas we construct a continuous path between two complete pieces in which every intermediate must itself be coherent music; they could, however, serve as endpoint generators within our framework.}


\subsection{Text-Guided Music Editing}
As background for our secondary evaluation of semantic editing, training-based approaches require paired data or retraining~\citep{wang2023audit,han2024instructme,zhang2024instructmusicgen}. Closer to our setting, zero-shot methods edit genre, mood, and instrumentation by word swapping (MusicMagus~\citep{zhang2024musicmagus}) or self-attention probing (Melodia~\citep{yang2026melodia}); these and a broader set of zero-shot approaches~\citep{manor2024zeroshot,xu2024promptguided,sioros2025editgen} produce only a single, cross-attention-conditioned edit per instruction rather than a morph trajectory.

\section{Preliminaries}
Our method builds on latent diffusion~\citep{rombach2022high}, where data $\mathbf{x}\sim p_{\mathrm{data}}(\mathbf{x})$ is encoded to a latent $\mathbf{z}$ by a pre-trained variational autoencoder~\citep{kingma2013auto} and corrupted as $\mathbf{z}_t = (1-t)\mathbf{z} + t\bm{\epsilon}$ with $\bm{\epsilon} \sim \mathcal{N}(0,I)$ under flow matching~\citep{lipman2023flow}. A diffusion transformer \citep{peebles2023scalable} learns the velocity field $v_{\bm{\theta}}(\mathbf{z}_t, t, \mathbf{c})$, conditioned on an arbitrary signal $\mathbf{c}$, by minimizing $\mathbb{E}[\|v_{\bm{\theta}}(\mathbf{z}_t,t,\mathbf{c}) - (\bm{\epsilon} - \mathbf{z})\|_2^2]$, and generation integrates the ODE $\dot{\mathbf{z}}_t = v_{\bm{\theta}}(\mathbf{z}_t,t,\mathbf{c})$ from $t=1$ (a Gaussian $\mathbf{z}_1$) to $t=0$. Because this ODE is deterministic, it can also be run forward from a clean sample to yield a latent $\mathbf{z}_\tau$ from which reverse integration exactly recovers it, a pass referred to as \emph{inversion} \citep{mokady2023null, rout2025semantic}.

Conditioning enters through a few pathways: with cross-attention, $\mathbf{c}$ retains its sequence structure and each latent token attends to it individually; with self-attention, $\mathbf{c}$ is concatenated to the target input tokens and masked from the output. With modulation, all global, sequence-independent conditions are instead collapsed into a single per-timestep vector $\mathbf{c}_t = \mathbf{e}_t + \mathbf{c}$
where $\mathbf{e}_t$ is a time embedding and $\mathbf{c}_\text{}$ is the sum of the remaining global conditions. A per-block MLP $g_\ell$ then maps $\mathbf{c}_t$ to a channel-wise scale and shift applied after LayerNorm: $(\mathbf{a}_{\ell,t}, \mathbf{b}_{\ell,t}) = g_\ell(\mathbf{c}_t)$, $\text{AdaLN}_\ell(\mathbf{h}; \mathbf{c}_t) = \mathbf{a}_{\ell,t} \odot \text{LayerNorm}(\mathbf{h}) + \mathbf{b}_{\ell,t}$ \citep{perez2018film, peebles2023scalable}. Since $(\mathbf{a}_{\ell,t}, \mathbf{b}_{\ell,t})$ broadcasts identically across positions, modulation is best suited for style token.
\section{Method}\label{sec:method}
\rb{Given a source song $A_L$ and a target song $A_R$, either provided or generated from a text instruction, our goal is to generate a morph path $\mathbf{A} = \{A_j\}_{j=0}^{J}$, with $A_0 = A_L$ and $A_J = A_R$, whose intermediates move gradually from one endpoint to the other} while remaining semantically and structurally aligned to both. The central difficulty is that style \rb{(e.g., genre, instrumentation, timbre)} and structure \rb{(e.g., beats, phrases)} are not cleanly separable: any single representation carries a mixture of the two. Rather than trying to disentangle them, \rb{we carry each through a separate pathway of the flow model and interpolate them independently.} 

\textbf{Overview.} \rb{Intuitively, we first put the two songs on a common beat grid, then describe each song twice: once by how it sounds, as a style token, and once by how it unfolds in time, as a partially noised latent. Morphing then amounts to blending the two songs' descriptions of each kind separately, by an amount $\lambda$, and letting the model render a new song from the blended pair} (\fref{fig:inference}).

\rb{More concretely, the procedure has four steps} (Algorithm~\ref{morph_algo}). (1) Align: we tempo- and beat-align $A_L$ and $A_R$ (\sref{sec:beat-align}). (2) Encode: we extract a style token $\mathbf{s}$ with $E_s$ (\sref{sec:style-token}) and invert~\citep{rout2025semantic} to $t_\text{inv}$ to get a structural latent $\mathbf{z}_{t_\text{inv}}$ (\sref{sec:structural-latent}). (3) Interpolate: for each $\lambda = j/J$, we slerp the two style tokens and, separately, the two structural latents (\sref{sec:slerp}). \rb{(4) Denoise: we denoise each interpolated latent from $t_\text{inv}$ to $0$ with its interpolated style token supplied through modulation, yielding the morph path $\mathbf{A}$}.
\label{sec:procedure}
\subsection{Tempo and Beat Alignment}
\label{sec:beat-align}

Two tracks cannot be blended meaningfully until they share a common musical time, and this is exactly the problem a DJ solves before mixing two songs: they first match the tempo of the two tracks and then align their beats and downbeats, so that the mix lands on a single coherent pulse rather than two competing ones. If the endpoints disagree on tempo or bar position, that disagreement is baked into whatever we later extract from them and no downstream interpolation can remove it: drum hits smear, harmonic changes conflict, and intermediate samples inherit conflicting bar positions.

We therefore rhythmically align the endpoints before extracting the style token and structural latent, using an off-the-shelf tempo and beat tracker~\citep{bock2016madmom,matthewdavies2019temporal} that estimates each track's tempo (BPM) along with its beat and downbeat markers.

\textbf{Obtaining aligned endpoints.} We support two input forms.

\textit{A pair of tracks.} When both endpoints are given, we estimate the tempo and beat pattern of the left track $A_L$ and right track $A_R$, and time-stretch $A_R$ to match $A_L$'s tempo (or equivalent matching) \footnote{Left and Right Track refer to the morphing endpoints, not stereo channels.}. Tempo matching alone, however, is not sufficient, as two clips can share the same BPM yet still be misaligned if they begin at different positions in the bar. We therefore also time-shift the right (or left) track so that the downbeat and beat patterns coincide, and crop both tracks to a common length.

\textit{A track and an edit prompt.} When only $A_L$ and an edit direction are given, we first synthesize the right endpoint and then morph $A_L$ toward it. We analyze $A_L$'s tempo and beat pattern, convert the \textit{edit prompt} into a \textit{generation prompt} using the right source caption (provided directly or generated) and the estimated tempo via a standard text LLM, generate a synthetic target song slightly longer than the source, and beat-align and crop it.

\subsection{Semantic Style Token}
\label{sec:style-token}

\begin{algorithm}[t!]
\footnotesize
\caption{MusicMorpher Algorithm}
\label{morph_algo}
\SetKwInOut{Input}{Input}
\SetKwInOut{Output}{Output}

\Input{Frozen DiT $v_{\bm{\theta}}$, endpoint left and optional right ${A}_L, A_R$, style encoder $E_s$, latent encoder $E_v$, interpolation steps $J$}

\BlankLine
Tempo and beat align inputs. If left only, generate right endpoint following~\sref{sec:beat-align}.
\BlankLine
$\mathbf{z}^L, \mathbf{z}^R = E_v (A_L), E_v (A_R)$
\BlankLine
Solve $\dot{\mathbf{z}}_{t}^{L}=v_{\bm{\theta}}(\mathbf{z}_{t}^{L},t, \emptyset)$ and $\dot{\mathbf{z}}_{t}^{R}=v_{\bm{\theta}}(\mathbf{z}_{t}^{R},t, \emptyset)$ from $t=0$ to $t=t_\text{inv}$ \tcp{Invert endpoints}
\BlankLine
$\mathbf{s}^L, \mathbf{s}^R \gets E_s(\mathbf{z}^L), E_s(\mathbf{z}^R)$ \tcp{Style tokens}
\BlankLine
$\mathbf{s}^{j} \gets \text{Slerp}(\mathbf{s}^{L}, \mathbf{s}^{R}, j/J)$ \tcp{Interpolate style tokens}
$\mathbf{z}_{t_\text{inv}}^{j} \gets \text{Slerp}(\mathbf{z}_{t_\text{inv}}^{L}, \mathbf{z}_{t_\text{inv}}^{R}, j/J)$ \tcp{Interpolate latents}
\BlankLine
Solve $\dot{\mathbf{z}}_{t}^{j}=v_{\bm{\theta}}(\mathbf{z}_{t}^{j},t,\mathbf{c}_{t}^{j})$ backward from $t=t_\text{inv}$ to $t=0$
\BlankLine
\Return $[\mathbf{z}^L, \mathbf{z}^1, \dots, \mathbf{z}^{J-1}, \mathbf{z}^{R}]$
\end{algorithm}
\vspace{-1ex}

A song's global style, meaning its performance, instrumentation, and the character of its mix, is largely a property of the whole clip rather than of any particular moment, so we summarize it into a single vector that emphasizes global style over temporal structure. Because this vector is global and position-invariant, we inject it through AdaLN modulation rather than attention: routing it through cross- or self-attention would entangle style with the per-block query, key, and value projections, whereas modulation applies it uniformly across the sequence and leaves the attention stream to carry the bulk of temporal and structural details. This mirrors findings in text-to-image transformers, where the modulation space is semantically editable and differences between modulation vectors act as edit directions~\citep{garibi2025tokenverse}. Because the inverted latent is not itself style-free, this separation is one of emphasis, not a clean split; what makes it work is that during denoising the modulation signal steers the trajectory toward the interpolated style, so the token governs the resulting style while the latent anchors structure. \rb{We call this token `semantic' in the sense that it captures clip-level attributes that text typically describes, such as genre, instrumentation, timbre, and mood, rather than when musical events occur.}  

\subsection{Structurally Aligned Latents}
\label{sec:structural-latent}

\begin{figure}
    \centering
    \includegraphics[width=1\linewidth]{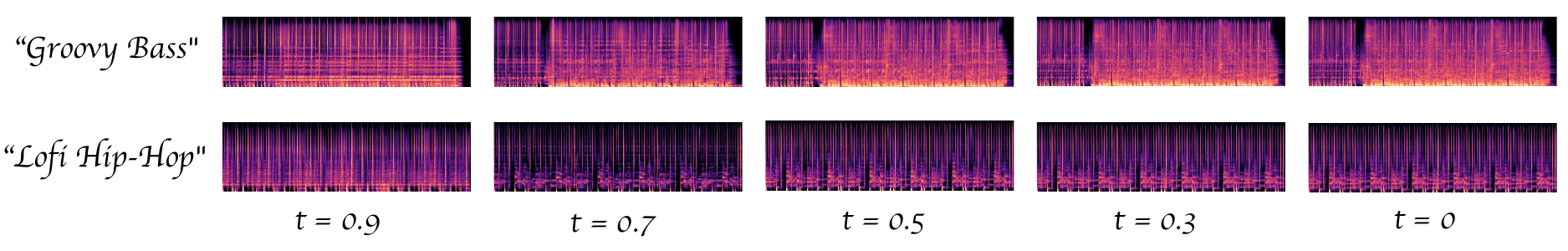}
    \caption{Generated music across denoising timesteps. Each panel shows the model's predicted clean latent decoded to a mel-spectrogram, where $t$ is the denoising progress ($t{=}1$: pure noise, $t{=}0$: fully denoised). Left: the text prompt condition for each sample. The coarse spectrogram structure emerges early — by $t{=}0.7$ the estimate already closely resembles the final output at $t{=}0$.}
    \label{fig:structure_latents}
\end{figure}

Structure is what distinguishes one moment of a piece from the next, and only the latent token sequence can represent it, since the style token, entering through modulation, carries only a global, position-invariant summary; the latent is therefore where we act on structure. In diffusion models the high-noise steps fix global structure while later steps fill in detail, so inverting an endpoint only up to a noise level $t_\text{inv}$ yields a latent that still carries its structural skeleton \citep{icml25_ditto, novack2024ditto2, mahajan2026readitguidancecontrolimage, luo2024readoutguidance}, see \fref{fig:structure_latents}. The level matters: our FreeMorph baseline instead interpolates in clean latent space at $t=0$, which we later show forfeits structure and underlies its near-mixing behavior in \sref{sec:qual}. We therefore invert each endpoint to $t_\text{inv}$, obtaining latents $\mathbf{z}^L_{t_\text{inv}}, \mathbf{z}^R_{t_\text{inv}}$ where structure is exposed to interpolation.

\subsection{\rb{Interpolating Style Tokens and Latents}}
\label{sec:slerp}

\rb{A single style token also makes interpolation natural. Blending two styles is just a matter of combining their tokens, and the normalization inside AdaLN dictates how that combination must be done. AdaLN normalizes each token by its own mean and standard deviation, so the normalized token $\hat{\mathbf{u}}$ has exactly zero mean and norm} $\sqrt{d}$, not merely on average. \rb{Every token therefore lies on the same surface, a sphere of radius} $\sqrt{d}$ \rb{sliced by a hyperplane through the origin. Linear interpolation leaves that surface, since the straight segment between two tokens cuts through the sphere's interior, and the subsequent affine step} $\gamma \odot \hat{\mathbf{u}} + \beta$ then carries such a point off the surface real tokens occupy, giving a conditioning vector the model was never trained to read. We therefore blend the two tokens with spherical linear interpolation(slerp)~\citep{shoemake1985animating,karras2019style}, which traces the arc along the sphere rather than a straight chord through its interior:
\begin{align*}
\hat{\mathbf{u}}_\lambda = \frac{\sin((1-\lambda)\omega)}{\sin\omega}\hat{\mathbf{u}}_1 + \frac{\sin(\lambda\omega)}{\sin\omega}\hat{\mathbf{u}}_2, \qquad \mathbf{s}_\lambda = \gamma \odot \hat{\mathbf{u}}_\lambda + \beta,
\end{align*}
\rb{which keeps every $\mathbf{s}_\lambda$ on the surface the endpoint tokens occupy, for any $0 \le \lambda \le 1$. Slerp thus keeps intermediate tokens inside the distribution the frozen model conditions on.}

\rb{We interpolate this latent independently of the style token, each in its own space, so blending one never perturbs the other. We do so with slerp, as for the style token above, but now for a distributional reason: a latent at high noise sits near an isotropic Gaussian, whose mass concentrates on a thin shell, and a straight segment between two such latents slips off that shell to a noise level the model never saw, whereas the arc stays on it. We keep $t_\text{inv}$ high enough that structure has formed yet low enough that this geometry holds.}

\subsection{Training Style Tokens}
\label{app:training}

\begin{wrapfigure}{r}{0.5\textwidth}
	\vskip -0.4in
	\centering
    \includegraphics[width=\linewidth]{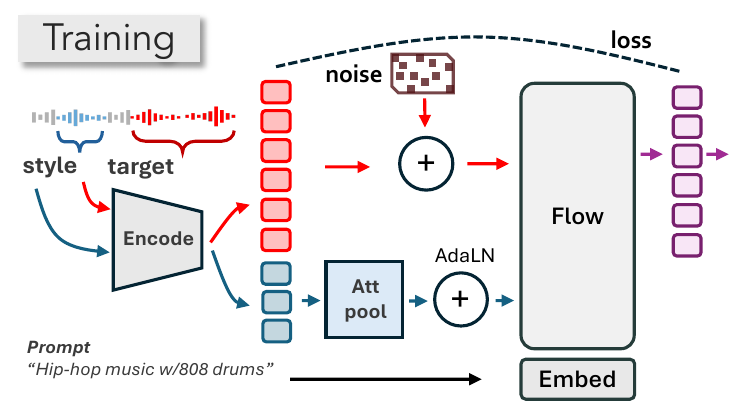}
	\vskip -0.1in
    \caption{\textbf{Training.} From one song we take a style region and a target region. The style latents are attention-pooled into a single token, applied to the flow transformer via AdaLN, while the noised target latents drive a standard flow loss.}
	\label{fig:training}
\end{wrapfigure}
We visualize our training process in~\fref{fig:training}. The style token processing consists of feeding variable-length VAE latents into a learned attention pooling layer, trained on-the-fly during flow model training, that summarizes the style of a song and is applied via AdaLN modulation.

For the learned attention pooling, a single learned query $\mathbf{q}$ attends over the reference latent $\mathbf{z}^\text{ref} \in \{\mathbf{z}^L, \mathbf{z}^R\}$ through one multi-head cross-attention layer~\citep{yu2022coca}, $\mathbf{u} = \text{MHA}(\mathbf{q}, \mathbf{z}^\text{ref}, \mathbf{z}^\text{ref})$, pulling in information that reflects persistent stylistic factors, followed by an affine LayerNorm $\mathbf{s} = \text{LayerNorm}_{\gamma,\beta}(\mathbf{u})$ that places the pooled vector in the regime the model reads. This adapter is trained via that same target/reference pairing, reconstructing the target conditioned on the reference; the setup follows \mbox{DiffRhythm~\citep{ning2025diffrhythm}}, but replaces its LSTM final-state pooling with query-based attention pooling. Compressing the reference into a single order-independent vector makes it harder to copy fine-grained temporal content verbatim, although the token may still carry over some musical content. See Appendix~\ref{app:base} for further details.


\section{Experiments}
\subsection{Experimental Details}
\label{sec:exp_details}
\textbf{Overview.} We implement our method on top of a standard latent-flow transformer~\citep{peebles2023scalable}, fixing the number of interpolation steps to $J = 10$ and the noise-caching timestep to $t_{\text{inv}} = 0.7$; Tempo \& Beat aligned is the default condition unless stated otherwise. For evaluation, an LLM generates 4{,}500 text-prompt pairs spanning diverse genres, styles, and moods; the first prompt of each pair yields the left endpoint, and the right endpoint is generated under each of three alignment conditions between the endpoints, Tempo \& Beat (both matched), Tempo (tempo matched only), and None (no alignment), for $4{,}500 \times 3 = 13{,}500$ morph paths total.
We compare against two image-morphing methods, FreeMorph~\citep{cao2025freemorph} and FlowMorph~\citep{zheng2026flowmorph}, and two semantic-editing methods SDEdit~\citep{meng2022sdedit} and RF-Inversion~\citep{rout2025semantic}, \rb{and one audio morphing method, MorphFader} ~\citep{kamath2025morphfader}, all reimplemented under the same backbone, scheduler, and decoder for fairness. For simplicity, we measure morphing quality with FAD$_{\text{sum}}$: for each intermediate $A_{j}$ $(j=1,...,J-1)$ we compute its FAD against the two endpoints $\{A_{L},A_{R}\}$ as the reference set, and sum these $J-1$ FAD values. Near $\lambda=0$ or $1$ an intermediate almost coincides with an endpoint, so its FAD is tiny; summing across the path is what captures the overall trend rather than these near-trivial extremes. Because it sums $J-1$ per-point FADs, FAD$_{\text{sum}}$ is large in absolute magnitude, so only relative comparisons across methods, computed identically, are meaningful. Crucially, the reference endpoints are themselves generated by our base model rather than real audio. This is a deliberate choice: against real references, a large FAD$_\text{sum}$ has two indistinguishable causes, a base model that generates poorly and a morph that interpolates poorly, and the metric cannot separate them. Generating the endpoints from the same model holds generation quality fixed on both sides, so FAD$_\text{sum}$ varies only with the morph. We report it across the LAION-CLAP, MuQ, and MusicFM backbones (full details in \aref{app:full_quant}).

\textbf{Morph Path Smoothness (MPS).} We further propose Morph Path Smoothness (MPS), a new metric that quantifies the smoothness of a morph path. The first-order and second-order smoothness used in the image domain~\citep{parihar2026kontinuous} measures only the largest change between two adjacent points; we find that rankings based on this metric correlate poorly with human preference, see~\aref{app:mps}. We therefore start from two properties a smooth path should satisfy: the distance from the left endpoint should increase monotonically, and the distance between the two endpoints should serve as its upper bound; \rb{these properties apply to the average path over many pairs rather than to individual paths, and such an average path can be reparameterized to a straight line in normalized distance-to-left; we use linearity as a reference rather than a requirement.} Concretely, we average each path's normalized distance-to-left curve across the evaluation set, smooth it, and fit a least-squares line to this empirical mean curve. We then measure, as a residual, how far each individual morph point's normalized distance departs from this fitted line, and call the mean of its absolute value and the mean of its square \textbf{MAR} and \textbf{MSR}, respectively, see \aref{app:mps}. Since the two statistics reproduce the same ranking under every condition in~\aref{app:full_quant}, we report MAR as the representative value.

\begin{table*}[t]
\centering
\caption{Comparison of the four morphing methods under the default Tempo \& Beat setting, across three embedding backbones. Our method attains the best score on both morphing quality (FAD$_{\text{sum}}$$\downarrow$) and path smoothness (MPS, reported via its representative statistic MAR$\downarrow$) in every backbone. Full results across all backbones and alignment conditions (including MSR) are given in~\aref{app:full_quant}.}
\label{tab:main}
\resizebox{\linewidth}{!}{%
\begin{tabular}{l ccc ccc}
\toprule
& \multicolumn{3}{c}{FAD$_{\text{sum}}$$\downarrow$}
& \multicolumn{3}{c}{MAR$\downarrow$} \\
\cmidrule(lr){2-4}\cmidrule(lr){5-7}
Method & LAION-CLAP & MuQ & MusicFM
       & LAION-CLAP & MuQ & MusicFM \\
\midrule

FreeMorph
& \underline{0.9638}
& \underline{131.3430}
& \underline{122.3049}
& \underline{0.1226}
& 0.1265
& \underline{0.0907} \\

FlowMorph
& 2.8445
& 212.3344
& 429.9906
& 0.1549
& \underline{0.1238}
& 0.1166 \\

\rb{MorphFader}
& \rb{5.4756}
& \rb{489.0581}
& \rb{887.6795}
& \rb{0.1924}
& \rb{0.2625}
& \rb{0.2812} \\

MusicMorpher (Ours)
& \textbf{0.4914}
& \textbf{41.2353}
& \textbf{46.9421}
& \textbf{0.0968}
& \textbf{0.0934}
& \textbf{0.0664} \\

\bottomrule
\end{tabular}
}
\end{table*}

\pagebreak
\subsection{Quantitative Results}
\label{sec:quant}

\begin{wrapfigure}{r}{0.48\textwidth}
	\centering
    \includegraphics[width=\linewidth]{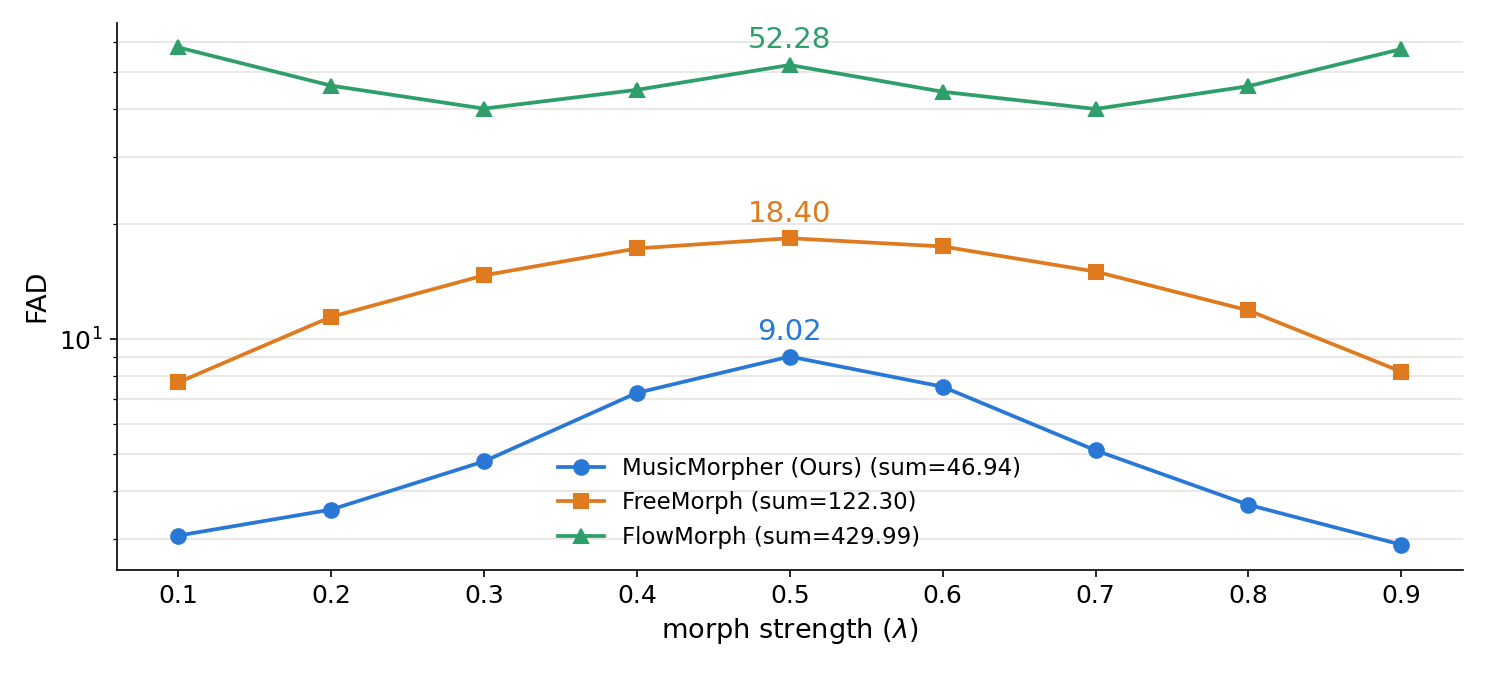}
    \caption{FAD across morph strength $\lambda$. Our method stays below both baselines at every $\lambda$; FreeMorph and ours peak at $\lambda=0.5$. Legend gives the summed FAD.}
	\label{fig:fad_curve}
    \vskip -0.1in
\end{wrapfigure}


\paragraph{Morphing quality and smoothness.} \tref{tab:main} shows that our method attains the lowest FAD$_{\text{sum}}$ and MAR across all three backbones. Because a summed score could in principle come from a few favorable operating points, \fref{fig:fad_curve} breaks FAD down over the morph strength $\lambda$: our method stays below both baselines at every $\lambda$, not only in aggregate. FreeMorph and ours peak near $\lambda=0.5$, where the two clips are mixed most evenly and the morph is hardest to keep realistic, and the ordering holds throughout: our summed FAD is roughly a third of FreeMorph's and nearly an order of magnitude below FlowMorph's.
\paragraph{Semantic Editing.} Figure~\ref{fig:editing} evaluates semantic editing obtained for free from a midpoint of the morph path, as a trade-off between audio quality (FAD) and edit-direction alignment (CLAP directional similarity). We sweep each baseline along its natural strength axis: noise strength for SDEdit and RF-Inversion, edit-target strength $\lambda$ for FreeMorph. In every case higher CLAP alignment comes at higher FAD; FlowMorph and MorphFader are excluded as both methods' FAD exceeds the plot range. In contrast, our method reaches quality-alignment trade-offs beyond any baseline's sweep, all without instruct-edit training.
\subsection{Qualitative Results}
\label{sec:qual}

\begin{figure}[b]
\vspace{-0.5em}
    \centering
    \begin{minipage}[t]{0.47\linewidth}
        \centering
        \includegraphics[width=\linewidth, height=4.2cm]{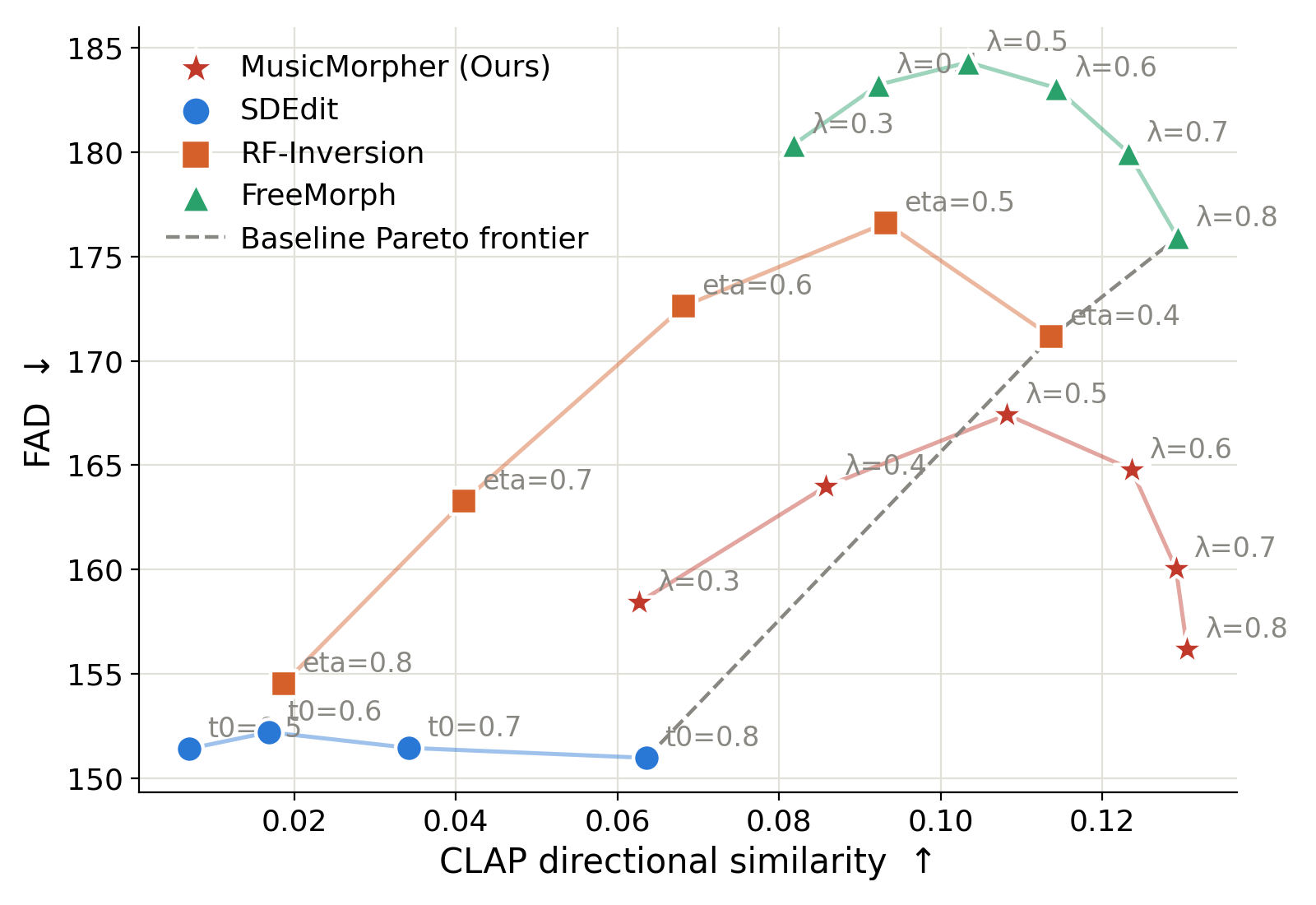}
        \caption{Semantic editing as a by-product of morphing, as a quality (FAD) versus edit-alignment (CLAP directional similarity) trade-off. Our method reaches points beyond every baseline's Pareto frontier.} 
        \label{fig:editing}
    \end{minipage}
    \hfill
    \begin{minipage}[t]{0.47\linewidth}
        \centering
        \includegraphics[width=\linewidth, height=4.2cm]{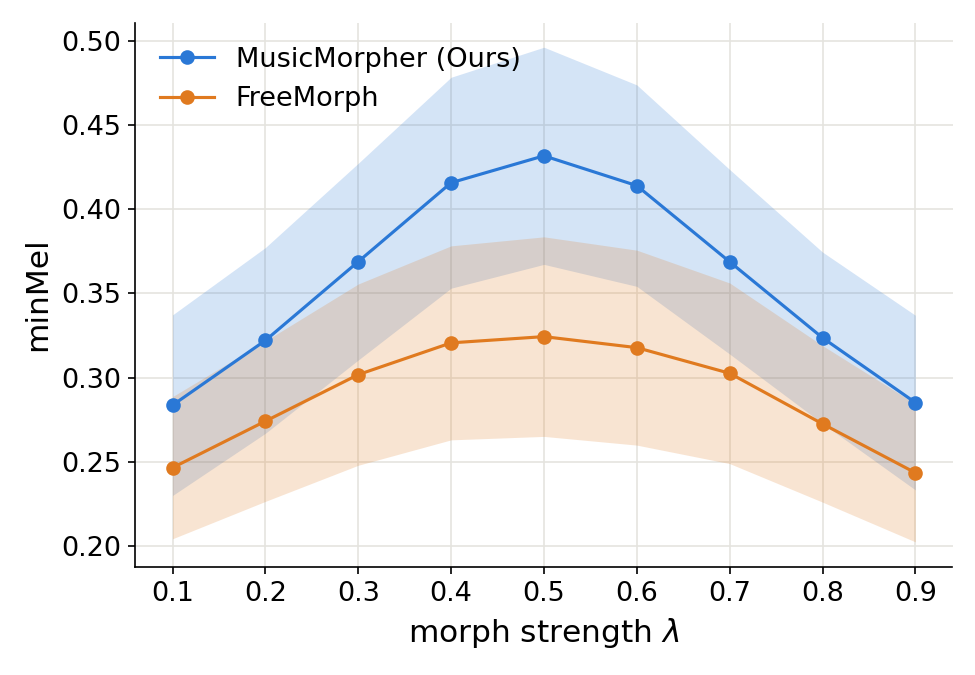}
        \caption{Mixture divergence $\mathrm{minMel}(\lambda)$ vs.\ morph strength, averaged over the eval subset (shaded: $\pm1$ std). FreeMorph stays closer to the linear-mixing path across $\lambda$, while ours departs from it in the middle.}
        \label{fig:mixdiv}
    \end{minipage}
    \vspace{-1ex}
\end{figure}

\paragraph{FreeMorph reduces to naive mixing.} The metrics above do not explain \emph{why} the baselines fail; we now show it directly. A real morph should produce intermediates that go beyond a trivial blend of the two endpoints. We test this with a mixture-divergence measure. At each strength $\lambda$, we ask how well the generated intermediate can be reproduced by simply blending the two endpoints' log-mel spectrograms: we take the best-matching blend over all ratios $\beta$ and measure the residual $\ell_2$ distance, $\mathrm{minMel}(\lambda)$. A smaller value means the output is closer to a plain linear mix of the two songs. Figure~\ref{fig:mixdiv} shows that FreeMorph sits far closer to this mixing path than ours across the entire range of $\lambda$, and the gap is widest in the middle, where a genuine morph should depart most from a blend. Notably, this holds even under Tempo \& Beat alignment, the setting most favorable to morphing: even when handed two rhythmically matched endpoints, it largely just mixes them rather than synthesizing a new intermediate.

\begin{figure}[t]
\centering
\includegraphics[width=0.85\textwidth]{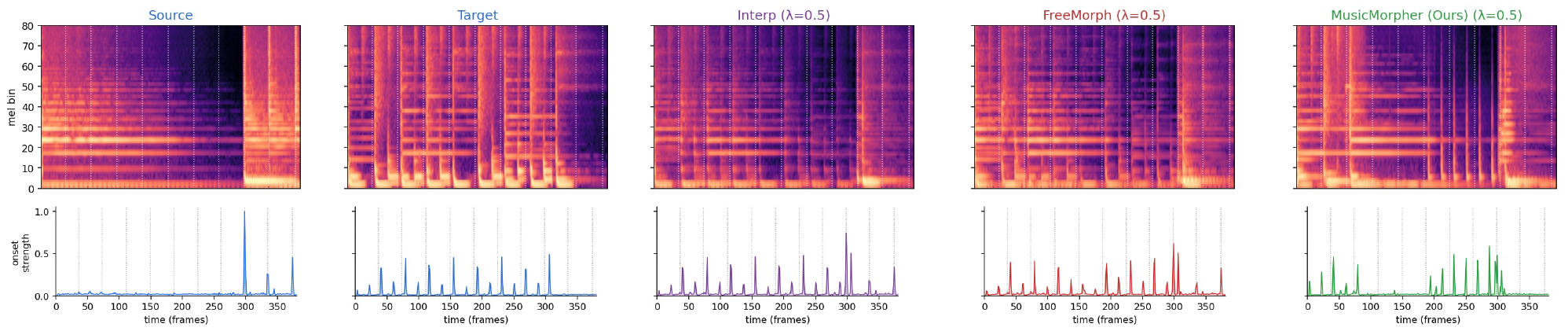}
\caption{Source, target, and three $\alpha=0.5$ midpoints of naive interpolation, FreeMorph, and ours, on an unaligned pair. Onset-strength curves below each spectrogram; dashed lines mark source beats. FreeMorph's onset curve nearly matches the naive interpolation, overlaying both rhythms without combining them, while ours forms a new rhythm matching neither.}
\vspace{-1ex}
\label{fig:spectrogram_compare}
\end{figure}

\paragraph{This mixture-like behavior is audible as rhythmic breakdown.} Mixture divergence shows FreeMorph stays close to a linear mix, but not what that sounds like. We examine this with the \textit{onset-strength} curve, which traces how strongly percussive events occur over time. \fref{fig:spectrogram_compare} makes the equivalence visual on an unaligned pair, where the two songs have distinct rhythms. FreeMorph's onset curve is nearly indistinguishable from the naive interpolation, third versus fourth column: the source's onsets and the target's onsets both survive, each in its own place, so FreeMorph simply lays one rhythm over the other without combining them. Ours looks nothing like the interpolation: its onset curve is neither endpoint's, nor their sum, but a new pattern, showing that our midpoint synthesizes a single rhythm rather than superposing two.

\begin{wraptable}[8]{r}{0.5\textwidth}
    \vspace{-12pt}
    \centering
    \small
    \caption{Human A/B preference evaluation of music morphs.
    Win rates indicate majority preference from five raters.}
    \label{tab:human_ab}
    \vspace{-5pt}
    \begin{tabular}{lc}
        \toprule
        Comparison & Win Rate \\
        \midrule
        Ours vs. FlowMorph & \textbf{77\%} \\
        Ours vs. FreeMorph & \textbf{61\%} \\
        \midrule
        \textbf{Overall} & \textbf{69\%} \\
        \bottomrule
    \end{tabular}
\end{wraptable}

\paragraph{\rb{User Study.}} We conduct a blind A/B crowdsource listening study in which listeners compare a morph from our method against the same morph from either FreeMorph or FlowMorph (presented in random order) and select the one they prefer; details are in Appendix~\ref{app:user_study}. Each of the 176 morphs is compared against one of the baselines, and each comparison is rated by five listeners (1,744 votes from 75 listeners). Table~\ref{tab:human_ab} reports the fraction of comparisons in which the majority of listeners preferred our method ($N=348$, excluding 4 ties): ours is preferred in 77\% of comparisons against FlowMorph and 61\% against FreeMorph, for an overall preference of 69\%  (two-sided binomial test vs. 50\%: overall $p<10^{-11}$; vs. FlowMorph $p<10^{-11}$; vs. FreeMorph $p<0.01$).

\subsection{Ablation Studies}
\label{sec:ablation}

\begin{wraptable}{r}{0.5\textwidth}
    \vskip -0.35in
    \centering
    \caption{Component ablation, measured by MAR$\downarrow$ (Tempo \& Beat). Removing either component degrades smoothness; the style token matters more, consistently across backbones.}
    \label{tab:ablation}
    \resizebox{\linewidth}{!}{%
    \begin{tabular}{lccc}
        \toprule
        Configuration & LAION-CLAP & MuQ & MusicFM \\
        \midrule
        Ours (full)       & \textbf{0.0968} & \textbf{0.0934} & \textbf{0.0664} \\
        w/o style token   & 0.1181 & 0.1079 & 0.0896 \\
        w/o noise interp. & 0.1063 & 0.1116 & 0.0783 \\
        \bottomrule
    \end{tabular}%
    }
\end{wraptable}
\paragraph{Both components matter.} We now remove each of our own two design components, the semantic style token and the structural-latent (noise) interpolation, and measure how MAR degrades under the default Tempo \& Beat Aligned setting. \tref{tab:ablation} shows that both components matter, but by markedly different amounts. Removing the style token has the larger overall impact: MAR degrades by 16\% (MuQ) to 35\% (MusicFM) across every backbone even though the structural-latent interpolation is left intact. Removing the noise interpolation instead degrades MAR by 10\% (LAION-CLAP) to 19\% (MuQ)—less than half the effect of the style token, but consistent in direction across all three backbones. Our smoothness gains thus come from two independent components contributing at different magnitudes.

\begin{wraptable}{r}{0.5\textwidth}
\vskip -0.13in
    \centering
    \caption{Robustness across endpoint alignment, FAD$_\text{sum}$ on MusicFM embedding. Ours wins under every condition and degrades gently as alignment weakens.}
    \label{tab:alignment}
    \resizebox{\linewidth}{!}{%
    \begin{tabular}{l l ccc}
        \toprule
        & \multicolumn{3}{c}{Alignment} \\
        \cmidrule(lr){2-4}
        Method & T\&B & Tempo & None \\
        \midrule
        FreeMorph & 122.30 & 129.77 & 168.61 \\
        FlowMorph & 429.99 & 433.16 & 443.72 \\\midrule
        MusicMorpher (Ours)      & \textbf{46.94} & \textbf{47.71} & \textbf{55.11} \\
        \bottomrule
    \end{tabular}
    }
    \vspace{-1em}
\end{wraptable}
\paragraph{Robustness to input alignment.} Tempo \& Beat alignment has been our default setting so far, so here we ask how much performance varies it across our alignment configurations (Tempo \& Beat, Tempo, and None). Since two rhythmically mismatched songs cannot be blended without collision, we track it with FAD$_\text{sum}$ in Table~\ref{tab:alignment}. Our method attains the lowest FAD$_\text{sum}$ under every condition. Absolute scores rise as alignment weakens, as expected, but ours degrades far more gently than the baselines: from Tempo \& Beat to None, FAD$_\text{sum}$ grows by 15\% for us against 27\% for FreeMorph. Our tempo- and beat-alignment stage removes rhythmic disagreement before interpolation, so even unaligned inputs are brought onto a common grid rather than blended in conflict.
\section{Conclusion}
\rb{We present MusicMorpher, which morphs music by independently interpolating a style token, applied through modulation, and structurally aligned inverted latents. We focus on morphing \textit{music} and addressing core issues including rhythmic matching and structural similarity while maintaining high-quality outputs and fast generation speeds. We also propose Morph Path Smoothness (MPS) to measure morph smoothness. MusicMorpher outperforms image-based morphing methods adapted to music in both quality and smoothness, and can serve as a data pipeline for training general music editors and as a continuous-strength instruction-editing baseline without supervised instruct-edit training.}


\paragraph{Acknowledgments.} We thank Jayeon Li and Fang-Do Tsai for the helpful comments and feedback thought this project. We also thank several Adobe interns and Adobe Audio team who frequently listened to morphing samples and gave feedback as the project developed. This work was completed while Jay Mahajan was interning at Adobe Research.

\subsection*{AI use statement}
We used generative AI tools for agentic coding, paper writing, paper editing (to reduce length), create synthetic captions for our evaluation dataset across broad styles, assist with translation, search for related work, implement methods, support qualitative and thematic data analysis, and interpret results. We have not used generative AI tools to help develop theoretical models or conceptual frameworks, formulate mathematical claims, provide critical ingredients for proving mathematical claims, assist in the writing of proofs, propose or refine hypotheses, design or provide feedback on research  methodology or experiments, clean and reformat dataset and the rest of the required disclosure tasks are not applicable to this work.
We have reviewed all AI-assisted work including both code correctness, dataset caption, and all paper editing.



\subsection*{Ethics statement}
We are focused on advancing human creative control via editing and controllable generation tools with the goal of building tools useful for musicians. For training, we use licensed, internal data. 

\subsection*{Reproducibility statement}
We cannot release our code, model checkpoints, or training data as our base model is trained on licensed data. To keep our results as reproducible as possible, however, we specify our method as an explicit, deterministic algorithm (Algorithm~\ref{morph_algo}) built from off-the-shelf, publicly documented components (a pretrained VAE, an existing tempo and beat tracker~\citep{bock2016madmom,matthewdavies2019temporal}, and standard flow-matching inversion), and give full base-model architecture and training details in \aref{app:base}. Since two of our morphing baselines, FreeMorph and FlowMorph, were designed for image latents with no existing audio or music implementation, we reimplemented both ourselves for a text-to-music backbone; \aref{app:baseline_impl} documents this reimplementation in full so others adapting image-based morphing methods to audio can verify or reproduce our porting choices. We likewise reimplement the audio baseline MorphFader and a naive waveform crossfade (\aref{app:baseline_impl}). We also fully specify our proposed metric (Morph Path Smoothness; \aref{app:mps}) and our hyperparameter selection procedure (\aref{app:config_select}), so the evaluation protocol itself is reproducible on any comparable model or dataset, independent of our specific trained model. We intend to release the MPS scoring implementation itself, independent of our model and data release restrictions, so it can be applied directly to other morphing methods and datasets.

\bibliography{iclr2027_conference_corrected}
\bibliographystyle{iclr2027_conference}

\newpage

\appendix

\section*{Appendix}
This appendix is structured as follows: in Sec.~\ref{app:base} we discuss our base model implementation, in Sec.~\ref{app:baseline_impl} we discuss our implementation for our morphing baselines, in Sec.~\ref{app:config_select} we discuss how we selected our hyperparameters for our method and the baselines, in Sec.~\ref{app:abl} we conduct an ablation for our our prior baseline, FreeMorph, in Sec. ~\ref{app:user_study} we provide details on how our user study is conducted, in Sec.~\ref{app:mps} we provide an algorithm for our morphing metric, morph path smoothness (MPS) and show our metric agreement outperforms prior smoothness metrics, and in Sec.~\ref{app:full_quant} we provide our full quantitative results.


\section{Base Model Pretraining Details}
\label{app:base}

This appendix summarizes the pretraining setup of the base model. 
The model is a latent generative model whose generator is a diffusion transformer, $v_\theta$, trained via conditional flow matching in the latent space of a frozen stereo audio autoencoder. 

\paragraph{Audio autoencoder}
We represent audio in the continuous latent space of a frozen music autoencoder~\citep{casebeer2026generative}. 
The autoencoder encodes $44.1\,\mathrm{kHz}$ stereo waveforms as sequences of $d_z=128$-dimensional latent frames at a rate of approximately $12.3\,\mathrm{Hz}$ and decodes these sequences back to waveforms.
Consequently, each $32\,\mathrm{s}$ training crop is represented by 394 latent frames.

\paragraph{Generative objective}
We train a velocity field $v_\theta$ in this latent space using conditional flow matching along the straight probability paths of rectified flow~\citep{liu2023flow,lipman2023flow}. 
Let $\mathbf{x}_0$ denote a clean latent sequence drawn from the data distribution, and let $\mathbf{z}\sim\mathcal{N}(\mathbf{0},\mathbf{I})$. 
The interpolation path is
\begin{equation}
    \mathbf{x}_t = (1-t)\mathbf{x}_0 + t\mathbf{z},
    \qquad t\in[0,1],
    \label{eq:interpolant}
\end{equation}
such that $t=0$ corresponds to clean data and $t=1$ to Gaussian noise.
Given conditioning information $\mathbf{c}$, the model is trained to predict the constant velocity $\mathbf{z}-\mathbf{x}_0$:
\begin{equation}
\mathcal{L}_{\mathrm{CFM}}(\theta)
    = \mathbb{E}_{\mathbf{x}_0,\mathbf{z},t}
    \left[
        \left\|
v_\theta(\mathbf{x}_t,t,\mathbf{c})
            - (\mathbf{z}-\mathbf{x}_0)
        \right\|_2^2
    \right].
    \label{eq:cfm-objective}
\end{equation}
We sample $t$ from a logit-normal distribution following \citep{esser2024scaling}. 
At inference time, we generate samples by integrating the resulting flow ODE backward from $t=1$ to $t=0$ with Euler method. 

\paragraph{Backbone}
\label{app:base:arch}
The velocity field is parameterized by a 1.6-billion-parameter diffusion transformer~\citep{peebles2023scalable} operating over latent audio frames. 
The transformer comprises 16 blocks with model width $d=2048$ and 32 attention heads. 
Each block follows a LLaMA-style design~\citep{grattafiori2024llama}, using RMSNorm~\citep{zhang2019root}, SwiGLU activations~\citep{shazeer2020glu}, and rotary position embeddings~\citep{su2021enhanced}. 
Attention is implemented using FlashAttention~\citep{dao2022flashattention}. 
The model is conditioned on the flow time $t$, a text caption, and the style token; text conditioning is incorporated through cross-attention in every transformer block. 

\paragraph{Training data}
The model is pretrained on an internally curated, fully licensed corpus containing approximately 24,000 hours of music recordings. 
The corpus is predominantly instrumental.

\paragraph{Optimization}
Pretraining uses FSDP2 sharding, BF16 arithmetic, and activation checkpointing within the attention modules. 
We train with AdamW~\citep{loshchilov2018decoupled} at a batch size of 2048 across 8 NVIDIA A100 nodes, maintaining an exponential moving average (EMA) of the model parameters.

\section{Baseline Implementations}
\label{app:baseline_impl}
Two morphing baselines, FreeMorph and FlowMorph, are originally designed for image-based morphing and have no official audio or music implementation or reported numbers to compare against; we therefore reimplement both ourselves for our text-to-music model, porting each paper's operations as faithfully as possible and documenting every deviation below. \rb{We also implement MorphFader}.

\subsection{FreeMorph}

\paragraph{Overview.} For FreeMorph, we port the method from its image backbone to
our internal flow-transformer, so the two input images become two audio endpoints.
We retain the paper's two-stage recipe: a forward diffusion pass followed by a reverse
denoising pass---together with the guidance-aware spherical interpolation of the clean
latents ($z_{0,j}=\mathrm{slerp}(z_{0,\text{left}},z_{0,\text{right}},\alpha_j)$) and
the phase-gated self-attention schedule controlled by $\lambda_1,\dots,\lambda_4$. We
strictly follow the same attention operations (Eq.~5, 6, and 7) in the paper,
implemented via the ``Outer'' interpolation in which the morph query attends into each
endpoint's keys/values separately and the resulting outputs are blended. Since FreeMorph
performs its latent inversion via DDIM inversion and our backbone is a rectified-flow
model on which DDIM inversion is not applicable, we substitute
RF-Inversion~\cite{rout2025semantic} with $\eta=0$---i.e.\ a pure unguided ODE inversion,
matching the paper's unguided forward pass---to invert the latent variables. Following
the released code, we invert only the first $\lfloor \text{edit\_strength}\cdot T \rfloor$
steps to partial noise ($\text{edit\_strength}=0.8$) and denoise back, rather than looping
the full $T$ of the paper's Algorithm~1 pseudocode. Additionally, we avoid injecting
high-frequency noise at the end of the forward diffusion process as it produces artifacts
in our final output. Finally, whereas the paper conditions on LLaVA-generated captions
with classifier-free guidance ($\text{CFG}=7.5$), each endpoint's prompt conditions only
that side's forward-diffusion pass and the morph itself runs unguided ($\text{CFG}=1.0$)
under null text, so the morph is driven by the interpolated latent and blended attention
alone.

\paragraph{Hyperparameters.} For $(\lambda_1,\lambda_2,\lambda_3,\lambda_4)$ we use the
same values suggested in the paper, $(0.3, 0.6, 0.2, 0.6)$, applied as fractions of the
$T$ steps so they transfer directly to our sampler. We keep $T=80$ and set $\eta=0$ and
$\text{edit\_strength}=0.8$. For the number of intermediate samples we set $J=10$, finer than the paper's $J=5$,
to obtain a smoother morph trajectory and for a fairer comparison to our method.

\subsection{FlowMorph}

\paragraph{Overview.} For FlowMorph, we port the method from its FLUX.1-schnell image backbone to our
internal flow-transformer; because the method is training-free---the flow network stays
frozen and only latent-space variables are optimized---it transfers directly to any
rectified-flow model. We keep the paper's two-variable parameterization of a local
neighborhood around a clean latent $z$ at a single noise level $\sigma_i$,
$s(\Delta,u)=(z+\Delta)-(\sigma_{\text{last}}-\sigma_i)\,u$ (Eq.~5), where the offset
$\Delta$ carries geometry and the one-step vector $u$ carries semantics, and we fit
$(\Delta,u)$ with the frozen backbone so a single Tweedie revert reconstructs $z$
(Eq.~6). We adopt the paper's Flow-Interpolation mode (rather than its Flow-Optimizer
mode): each endpoint is optimized independently, and the two solutions are then mixed in
a decoupled way---the offsets $\Delta$ linearly (geometry) and the one-step vectors $u$
spherically (semantics: slerp direction plus lerp magnitude, Eq.~9--12)---before the
mixed state is advanced deterministically down the schedule to a clean latent. The main
adaptation is to our sampler's noise schedule, which descends from $\sigma{=}1$ (pure
noise) to $\sigma{=}0$ (clean): we anchor the parameterization at the VAE-encoded clean
latent $z$ and set the revert target to $\sigma_{\text{last}}=0$, so a single step
reverts fully to the clean level and drives the strongest possible semantic signal into
$u$. The optimization noise level is taken from the same schedule a fixed fraction of
the way through denoising, $\sigma_i=\sigma[\lfloor 0.35\,T \rfloor]$, matching the
paper's $t_i=35/100$. Because our backbone is not guidance-distilled---unlike
FLUX.1-schnell, whose decode uses no CFG and a sparse 4-step schedule $[35,55,75,95]$---we
advance the mixed state with the full deterministic Euler schedule from $\sigma_i$ down
to $0$, running the optimization at $\text{CFG}=1.0$ (plain conditional velocity,
matching the reference's guidance-free optimization) and decoding under the model's own
classifier-free guidance. Finally, we make two smaller deviations from the released
code, each of which improved quality in our setting: we replace the code's unsquared
$L_2$ reconstruction norm $\lVert \hat z - z\rVert$ with the mean-squared error, and we
initialize $\Delta=0$ with $u$ drawn from a shared Gaussian---keeping the two endpoints'
independently-optimized $u$ vectors in a common frame for the spherical mix---rather than
the paper's zero-init warm-started from the source's own averaged one-step predictions.

\paragraph{Hyperparameters.} We keep the paper's optimization settings: AdamW for $100$
steps with $\text{lr}_\Delta=0.04$ (offset) and $\text{lr}_u=0.01$ (one-step vector),
$\text{ti\_frac}=0.35$, and $\sigma_{\text{last}}=0$. The $L_2$ regularizer weights
$(\lambda_\Delta,\lambda_u)$ are left unspecified in the paper, so we default them to $0$
(disabled) and expose them as knobs. We use $T=80$ sampler steps and obtain $J=10$
intermediate samples.

\section{Configuration Selection}
\label{app:config_select}

\subsection{MusicMorpher Parameters}
We choose $t_{\text{inv}} = 0.7$ and $J = 10$ for our method. We choose $J = 10$ to get enough intermediate samples. For $t_{\text{inv}}$, we decide this based on rank-based maximin. We run our method on $t_{\text{inv}} = 0.8, 0.7, 0.6$ and collect FAD$_{\text{sum}}$ and Morph Path Smoothness (MPS) scores across the configurations. The results of all the configurations can be seen in Tables~\ref{tab:fad_all_config} and ~\ref{tab:morph_config_results}, Since we want a configuration that performs well across all quality, attribute, and
smoothness measurements, we rank the three settings separately on each individual
metric: the four FAD$_{\text{sum}}$ measures (LAION-CLAP, MuQ, MuQ-MuLan, and
MusicFM), the three MAR measures, and the three MSR measures. Rank $1$ denotes
the best value. For each setting, we then take the worst (maximum) rank across
all individual metrics, and rank-based maximin selects the setting with the best
worst-case rank. This procedure yields $t_{\text{inv}}=0.7$ consistently across the
Beat Aligned, Tempo Aligned, and No Alignment conditions, with a worst rank of
$2$ in each case. We therefore use $t_{\text{inv}}=0.7$ for subsequent experiments.

\begin{table}
\centering
\caption{Morph FAD (sum over weights) by alignment and method. Lower is better. \textbf{Bold}: best; \underline{underline}: second best.}
\BlankLine
\label{tab:fad_all_config}
\begin{tabular}{cccccc}
\toprule
Alignment & Method & LAION-CLAP & MuQ & MuQ-MuLan & MusicFM \\
\midrule
\multirow{3}{*}{Tempo \& Beat}
 & Ours ($t_{\text{inv}} = 0.8$) & 0.5054 & \textbf{34.5601} & \textbf{0.5746} & \textbf{46.3453} \\
 & Ours ($t_{\text{inv}} =0.7$) & \underline{0.4914} & \underline{41.2353} & \underline{0.6351} & \underline{46.9421} \\
 & Ours ($t_{\text{inv}} =0.6$) & \textbf{0.4893} & 48.7937 & 0.6881 & 48.5295 \\
\midrule
\multirow{3}{*}{Tempo}
 & Ours ($t_{\text{inv}} =0.8$) & \underline{0.5024} & \textbf{35.0949} & \textbf{0.5811} & \textbf{46.2386} \\
 & Ours ($t_{\text{inv}} = 0.7$) & \textbf{0.4904} & \underline{42.8571} & \underline{0.6451} & \underline{47.7108} \\
 & Ours ($t_{\text{inv}} = 0.6$) & 0.5266 & 57.1140 & 0.7283 & 56.6565 \\
\midrule
\multirow{3}{*}{None}
 & Ours ($t_{\text{inv}} = 0.8$) & 0.5287 & \textbf{44.2323} & \textbf{0.6345} & \textbf{51.9771} \\
 & Ours ($t_{\text{inv}} = 0.7$) & \underline{0.5117} & \underline{56.9850} & \underline{0.6977} & \underline{55.1062} \\
 & Ours ($ t_{\text{inv}} = 0.6$) & \textbf{0.5115} & 70.1255 & 0.7713 & 59.7302 \\
\bottomrule
\end{tabular}
\end{table}

\begin{table*}
\centering
\caption{Mean absolute residual (MAR) and mean squared residual (MSR) results by alignment and method. Lower is better. \textbf{Bold}: best; \underline{underline}: second best.}
\label{tab:morph_config_results}
\begin{tabular}{ll cc cc cc}
\toprule
& & \multicolumn{2}{c}{MusicFM} & \multicolumn{2}{c}{MuQ} & \multicolumn{2}{c}{LAION-CLAP} \\
\cmidrule(lr){3-4}\cmidrule(lr){5-6}\cmidrule(lr){7-8}
Alignment & Method & MAR$\downarrow$ & MSR$\downarrow$ & MAR$\downarrow$ & MSR$\downarrow$ & MAR$\downarrow$ & MSR$\downarrow$ \\
\midrule
\multirow{3}{*}{Tempo \& Beat}
  & Ours ($t_{\text{inv}} = 0.8$) & 0.0693 & 0.0073 & \underline{0.0958} & \underline{0.0142} & 0.0995 & 0.0143 \\
  & Ours ($t_{\text{inv}}= 0.7$) & \textbf{0.0664} & \textbf{0.0066} & \textbf{0.0934} & \textbf{0.0133} & \textbf{0.0968} & \textbf{0.0134} \\
  & Ours ($t_{\text{inv}} = 0.6$) & \underline{0.0678} & \underline{0.0068} & 0.0977 & 0.0146 & \underline{0.0984} & \underline{0.0138} \\
\midrule
\multirow{3}{*}{Tempo}
  & Ours ($t_{\text{inv}} = 0.8$) & 0.0697 & 0.0074 & \underline{0.0967} & \underline{0.0144} & 0.1003 & 0.0146 \\
  & Ours ($t_{\text{inv}} = 0.7$) & \textbf{0.0673} & \textbf{0.0067} & \textbf{0.0954} & \textbf{0.0139} & \textbf{0.0976} & \textbf{0.0136} \\
  & Ours ($t_{\text{inv}} = 0.6$) & \underline{0.0683} & \underline{0.0069} & 0.0995 & 0.0152 & \underline{0.0993} & \underline{0.0142} \\
\midrule
\multirow{3}{*}{None}
  & Ours ($t_{\text{inv}} = 0.8$) & \underline{0.0711} & \underline{0.0077} & \textbf{0.1001} & \textbf{0.0157} & 0.1004 & 0.0146 \\
  & Ours ($t_{\text{inv}} = 0.7$) & \textbf{0.0701} & \textbf{0.0074} & \underline{0.1038} & \underline{0.0172} & \textbf{0.0978} & \textbf{0.0138} \\
  & Ours ($t_{\text{inv}} = 0.6$) & 0.0735 & 0.0081 & 0.1144 & 0.0210 & \underline{0.0992} & \underline{0.0141} \\
\bottomrule
\end{tabular}
\end{table*}

\subsection{Semantic Editing Baselines}

Similarly for both RF-Inversion and SDEdit, we use rank-based maximin to decide which parameters to use in our evaluation. For SDEdit, we test values $t_0 = 0.5, 0.6, 0.7, 0.8$ and for RF-Inversion, we set $\gamma = 0.5$ and test values $\eta  = 0.4, 0.5, 0.6, 0.7, 0.8$. We measure FAD, Chroma L2, and CLAP directional scores. The results are seen in tables ~\ref{tab:sdedit_scores} and ~\ref{tab:rf_scores}. Computing the rank-maximin for each quantitative score, yield us $t_0 = 0.8$ for SDEdit and $\eta = 0.4$ for RF-Inversion.


\begin{table}
\centering
\caption{FAD, Chroma$_{\text{L2}}$, and CLAP directional similarity for SDEdit at different noising levels $t_0$. FAD and Chroma are distances (lower is better); CLAP cosine is similarity to the target prompt (higher is better). \textbf{Bold}: best; \underline{underline}: second best.}
\BlankLine
\label{tab:sdedit_scores}
\BlankLine
\begin{tabular}{lccc}
\toprule
Config & FAD\textsubscript{musicfm}$\downarrow$ & Chroma\textsubscript{L2}$\downarrow$ & CLAP\textsubscript{laion}$\uparrow$ \\
\midrule
$t_0=0.5$ & \underline{151.4017} & 1.4506 & 0.0070 \\
$t_0=0.6$ & 152.1933 & \underline{1.4503} & 0.0169 \\
$t_0=0.7$ & 151.4414 & 1.4510 & \underline{0.0342} \\
$t_0=0.8$ & \textbf{150.9620} & \textbf{1.4461} & \textbf{0.0636} \\
\bottomrule
\end{tabular}
\end{table}


\begin{table}
\centering
\caption{FAD, Chroma$_{\text{L2}}$, and CLAP directional similarity for RF-Inversion at different inversion strengths $\eta$. FAD and Chroma are distances (lower is better); CLAP cosine is similarity to the target prompt (higher is better). \textbf{Bold}: best; \underline{underline}: second best.}
\label{tab:rf_scores}
\begin{tabular}{lccc}
\toprule
Config & FAD\textsubscript{musicfm}$\downarrow$ & Chroma\textsubscript{L2}$\downarrow$ & CLAP\textsubscript{laion}$\uparrow$ \\
\midrule
$\eta=0.4$ & 171.1623 & \textbf{1.3993} & \textbf{0.1137} \\
$\eta=0.5$ & 176.6164 & \underline{1.4060} & \underline{0.0932} \\
$\eta=0.6$ & 172.6232 & 1.4191 & 0.0682 \\
$\eta=0.7$ & \underline{163.2779} & 1.4327 & 0.0410 \\
$\eta=0.8$ & \textbf{154.5221} & 1.4436 & 0.0187 \\
\bottomrule
\end{tabular}
\end{table}

\section{Ablations}
\label{app:abl}

\subsection{FreeMorph Ablation}

Additionally, we conduct an ablation on FreeMorph. For FreeMorph, the forward process starts with clean latents, interpolates them, and applies inversion along with attention operations. We argue interpolating the latents in the clean space is a critical flaw and believe that clean latents cannot hold proper structure. We perform an ablation where we invert the latents to $t_\text{inv} = 0.7$, skip the forward process and then continue the denoising process. The result of this ablation can be seen in Table ~\ref{tab:freemorph_abl} for Tempo and Beat Aligned audio. We observe that this in fact improves the smoothness significantly, however, the quality drops significantly. This indicates that interpolating in a noise space where structure is preserved can greatly improve the performance, however, semantic alignment using attention operations can hinder performance and therefore suggests that operating the modulation space for semantic editing is more ideal.

\begin{table*}[t]
\centering
\caption{FreeMorph Ablation Results. Best value per embedding backbone is in \textbf{bold}.}
\label{tab:freemorph_abl}

\setlength{\tabcolsep}{4pt}
\begin{tabular}{l ccc ccc}
\toprule
& \multicolumn{3}{c}{FAD$_{\text{sum}}$$\downarrow$}
& \multicolumn{3}{c}{MAR$\downarrow$} \\
\cmidrule(lr){2-4}\cmidrule(lr){5-7}
Method & LAION-CLAP & MuQ & MusicFM & LAION-CLAP & MuQ & MusicFM \\
\midrule
FreeMorph
& \textbf{0.9638}
& \textbf{131.3430}
& \textbf{122.3049}
& 0.1226
& 0.1265
& 0.0907 \\

+ Inversion
& 1.1375
& 168.3498
& 147.6169
& \textbf{0.0690}
& \textbf{0.0665}
& \textbf{0.0496} \\
\bottomrule
\end{tabular}
\end{table*}

\section{\rb{User Study Details}}
\label{app:user_study}

\begin{figure*}[t]
  \centering
  \includegraphics[width=\textwidth]{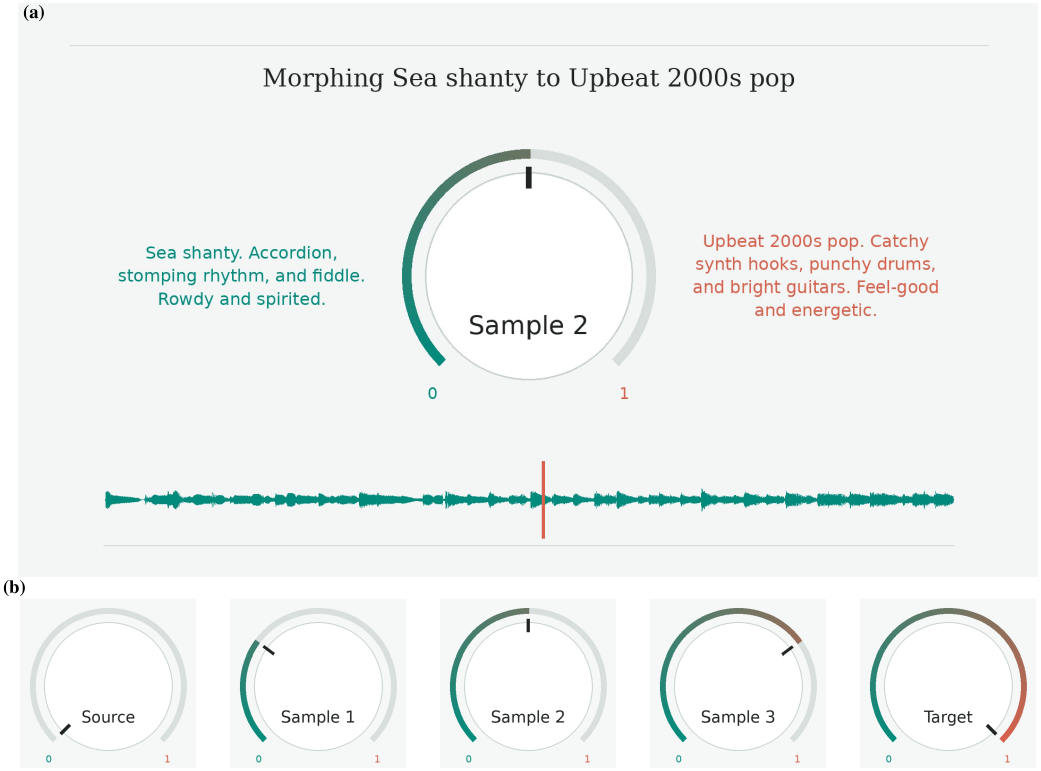}
  \caption{\rb{Example stimulus from the listening study. (a) Each morph is presented as a video showing the source (left) and target (right) prompts, a dial that advances from source to target as the stitched track plays, and the waveform with a playhead. (b) The dial at each of the five stitched samples, from the source to
  the target.}}
  \label{fig:user_study_video}
\end{figure*}

To conduct our user study, we use an LLM to generate text-prompt pairs spanning diverse genres, styles and moods, and use 176 of these pairs in the study. For each pair, the first prompt generates the left endpoint and the second prompt generates the right endpoint. Following Sec. ~\ref{sec:beat-align}, we beat-align the right endpoint to the left. For every method, we take $J=5$ samples along the morph. For each
sample, we detect the first measure of the track and stitch the five measures together, yielding a morph example of roughly 10 seconds. We deliberately use one measure per sample as each track is 32 seconds long by default, and asking listeners to hear more than 2.5 minutes per morph would be infeasible. We then render each stitched morph as a short video showing the left and right text prompts, with a dial in the center that tracks the progress of the morph as the track plays (see Figure ~\ref{fig:user_study_video}). We conduct a blind A/B listening test in which one sample comes from our method and the other from a baseline given the same endpoints and text prompts, presented in random order. For each comparison, we ask ``Which music morph track do you prefer?'' and record the response. No information about the listeners' background (e.g., location or ethnicity) is collected during the study.

We find that our method has a 77.1\% win rate against FlowMorph, a 60.7\% win rate against FreeMorph, and a 69\% win rate against both baselines. Using a two sided binomial test, we receive a p-value of $3 \times 10^{-13}$ against FlowMorph, a p-value of $0.006$ against FreeMorph, and a p-value $1.2 \times 10^{-12}$ against both baselines. This suggests that our method is statistically significant and differs from the baselines. 

\section{Morph Path Smoothness}\label{app:mps}

\subsection{Algorithm}
We provide a general algorithm for our morph metric, Morph Path Smoothness (MPS), in Algorithm ~\ref{morph_metric}.

\begin{algorithm}
\caption{Morph Path Smoothness Score (MPS)}
\label{morph_metric}
\SetKwInOut{Input}{Input}
\SetKwInOut{Output}{Output}
\SetKwFunction{MMD}{MMD}
\SetKwFunction{KernelSmooth}{GaussKernelSmooth}
\SetKwFunction{BestFit}{BestFit}
\SetKwFunction{Mean}{Mean}

\Input{Morph paths $P=\{A^i\}_{i=0}^{n-1}$ (each a sweep of $J{+}1$ samples),
       encoder $M$, steps $J$, residual power $p\in\{1,2\}$}
\Output{Linearity score $s$ (lower is better)}

\BlankLine
$\mathbf{D} \gets [\,0\,]^{\,J+1}$ \tcp*{accumulated mean curve}
$\mathcal{C} \gets []$ \tcp*{per-path normalized curves, kept for pass 2}
$\mathbf{g} \gets [\,0,\tfrac{1}{J},\dots,\tfrac{J-1}{J},1\,]$ \tcp*{uniform weight grid $\alpha_j$}

\BlankLine
\tcp{Pass 1: per-path normalized distance-to-left, averaged}
\For{$i = 0$ \KwTo $n-1$}{
    $\mathbf{E} \gets M(A^i)$ \tcp*{embed all $J{+}1$ steps}
    $c \gets \MMD(\mathbf{E}_0,\mathbf{E}_J)$ \tcp*{$\mathrm{MMD}(L,R)$, the normalizer}
    \For{$j = 0$ \KwTo $J$}{
        $\mathbf{d}^i_j \gets \MMD(\mathbf{E}_j,\mathbf{E}_0)\,/\,c$ \tcp*{normalized dist.\ to left}
    }
    $\mathcal{C}[i] \gets \mathbf{d}^i$\;
    $\mathbf{D} \gets \mathbf{D} + \mathbf{d}^i$\;
}
$\mathbf{D} \gets \mathbf{D}\,/\,n$ \tcp*{mean curve over paths}

\BlankLine
$\mathbf{X} \gets \KernelSmooth(\mathbf{g},\mathbf{D})$ \tcp*{1-D Gaussian kernel-inverse warp}
$f \gets \BestFit(\mathbf{X},\mathbf{D})$ \tcp*{least-squares line $f(x)=ax+b$}

\BlankLine
\tcp{Pass 2: residual of every sample about the fitted line}
$\mathbf{S} \gets []$\;
\For{$i = 0$ \KwTo $n-1$}{
    \For{$j = 0$ \KwTo $J$}{
        $r \gets \big|\,\mathcal{C}[i]_j - f(\mathbf{X}_j)\,\big|^{\,p}$\;
        $\mathbf{S}.\mathrm{append}(r)$\;
    }
}
$s \gets \Mean(\mathbf{S})$ \tcp*{$p{=}1$: mean abs residual; $p{=}2$: MSE}
\Return $s$
\end{algorithm}

\subsection{\rb{Human Agreement}}

\begin{figure}[t]
  \centering
  \includegraphics[width=0.7\columnwidth]{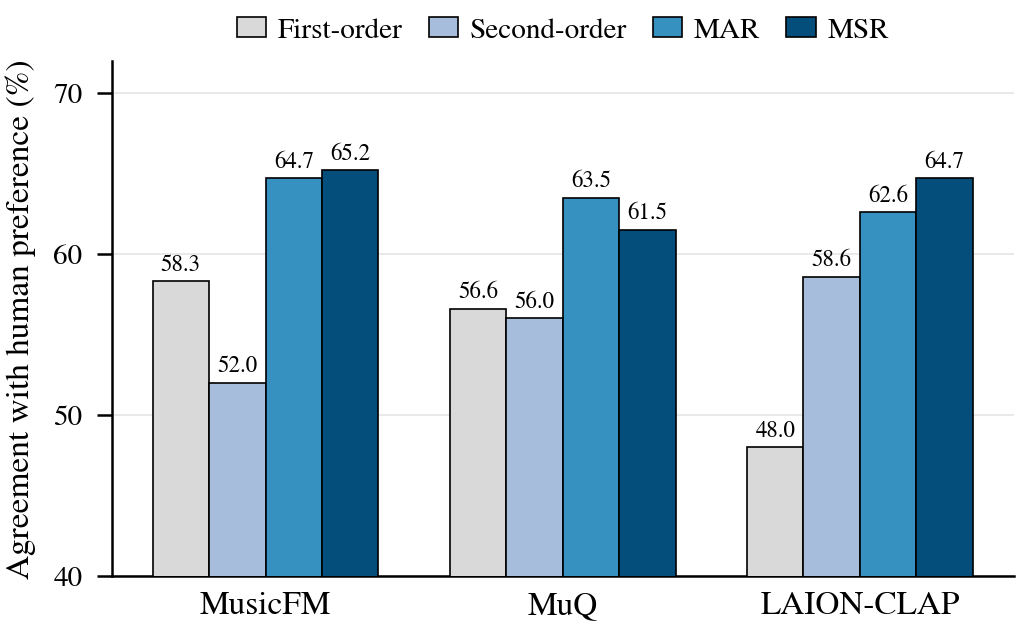}
  \caption{\rb{Agreement between each smoothness metric and listener preference, measured as the fraction of the $N=348$ A/B comparisons in which the morph with the better (lower) metric score is the one preferred by the majority of listeners. Metrics are computed with MMD distances in each embedding backbone.}}
  \label{fig:metric_agreement}
\end{figure}

We compare our morph path smoothness (MPS) metrics, MAR and MSR, against the first- and second-order smoothness metrics previously proposed for morphing in~\cite{parihar2026kontinuous}. For a fair comparison, all metrics use the same embedding backbones as our main results (MusicFM, MuQ and LAION-CLAP) and the MMD distance between morph samples. Using the same morphs and listeners as the listening study in Appendix~\ref{app:user_study}, we compute every metric for both morphs in each A/B comparison and measure agreement as the fraction of the $N=348$ comparisons in which the morph with the better (lower) metric score is the one preferred by the majority of listeners. Figure ~\ref{fig:metric_agreement} shows the results. Across all three backbones, MAR and MSR agree with listener preference more often than both first- and second-order smoothness.

\section{Full Quantitative Results}
\label{app:full_quant}

This section reports the complete quantitative results summarized in Section~\ref{sec:quant}: every embedding backbone, every alignment condition, and both smoothness statistics (MAR and MSR). \rb{We also add a naive crossfade comparison for a more complete analysis.}

\paragraph{Embedding backbones.} For the FAD embeddings we use MusicFM~\citep{musicfm}, MuQ and MuQ-MuLan~\citep{muq}, and LAION-CLAP~\citep{clap}. MusicFM and MuQ are per-frame encoders: we extract their hidden states (MusicFM from an intermediate conformer layer, MuQ from the final layer) and mean-pool along the token dimension into a single clip-level vector. LAION-CLAP yields a single projected, L2-normalized clip embedding. MuQ-MuLan's audio embedding is taken from the final average-pooled layer of its audio encoder, projected into the joint audio--text latent space and L2-normalized.

\paragraph{Morphing quality and smoothness.} Across all endpoint alignment settings and embedding configurations, our method achieves the lowest FAD$_{\text{sum}}$, indicating that intermediate samples maintain quality as the morph progresses, as well as the lowest mean absolute and mean squared residual distances, showing that our morphs are substantially smoother than all baselines, including MorphFader and a naive crossfade.




\begin{table}[t]
\centering
\caption{FAD$_{\text{sum}}$ (summed over the intermediate morph sequence; lower is better) per embedding backbone, grouped by beat-alignment condition with the five morphing methods compared within each. Best method per column (within a condition) in \textbf{bold}, second best \underline{underlined}.}

\BlankLine

\label{tab:morph_fad_sum}
\begin{tabular}{cccccc}
\toprule
Alignment & Method & LAION-CLAP & MuQ & MuQ-MuLan & MusicFM \\
\midrule
\multirow{5}{*}{Tempo \& Beat}
 & \rb{Naive Crossfade} & \underline{\rb{0.6019}} & \underline{\rb{94.7698}} & \underline{\rb{0.8083}} & \underline{\rb{85.8681}} \\
 & \rb{MorphFader} & \rb{5.4756} & \rb{489.0581} & \rb{4.1345} & \rb{887.6795} \\
 & FreeMorph & 0.9638 & 131.3430 & 1.6156 & 122.3049 \\
 & FlowMorph & 2.8445 & 212.3344 & 2.5587 & 429.9906 \\
 & Ours & \textbf{0.4914} & \textbf{41.2353} & \textbf{0.6351} & \textbf{46.9421} \\
\midrule
\multirow{5}{*}{Tempo}
 & \rb{Naive Crossfade} & \underline{\rb{0.6148}} & \underline{\rb{97.9166}} & \underline{\rb{0.8477}} & \underline{\rb{88.6891}} \\
 & \rb{MorphFader} & \rb{5.5314} & \rb{496.0707} & \rb{4.2061} & \rb{896.3487} \\
 & FreeMorph & 1.0047 & 139.7602 & 1.7368 & 129.7738 \\
 & FlowMorph & 2.8774 & 214.9338 & 2.5991 & 433.1636 \\
 & Ours & \textbf{0.4904} & \textbf{42.8571} & \textbf{0.6451} & \textbf{47.7108} \\
\midrule
\multirow{5}{*}{None}
 & \rb{Naive Crossfade} & \underline{\rb{0.6557}} & \underline{\rb{150.7730}} & \underline{\rb{0.9963}} & \underline{\rb{112.2977}} \\
 & \rb{MorphFader} & \rb{5.6815} & \rb{525.9480} & \rb{4.4116} & \rb{930.2400} \\
 & FreeMorph & 1.0955 & 201.4324 & 2.1062 & 168.6095 \\
 & FlowMorph & 2.8609 & 230.5778 & 2.6549 & 443.7206 \\
 & Ours & \textbf{0.5117} & \textbf{56.9850} & \textbf{0.6977} & \textbf{55.1062} \\
\bottomrule
\end{tabular}
\end{table}

\begin{table*}[t]
\centering
\caption{Morph Path Smoothness (MPS) on the linear-fit residual metric (Algorithm~\ref{morph_metric}), computed on the kernel-warped x-axis. For each embedding we report the mean absolute residual (MAR) and mean squared residual (MSR) of the normalized MMD trajectory about its line of best fit; lower is better. Per column within each alignment, the best is in \textbf{bold} and the second best is \underline{underlined}. In all cases, our method outperforms the baselines. Note that the naive crossfade scores poorly on MPS, so MPS does not reward simple mixing. }
\BlankLine



\centering

\label{tab:morph_results}
\begin{tabular}{cc cc cc cc}
\toprule
& & \multicolumn{2}{c}{MusicFM} & \multicolumn{2}{c}{MuQ} & \multicolumn{2}{c}{LAION-CLAP} \\
\cmidrule(lr){3-4}\cmidrule(lr){5-6}\cmidrule(lr){7-8}
Alignment & Method & MAR$\downarrow$ & MSR$\downarrow$ & MAR$\downarrow$ & MSR$\downarrow$ & MAR$\downarrow$ & MSR$\downarrow$ \\
\midrule
\multirow{5}{*}{Tempo \& Beat}
  & \rb{Naive Crossfade} & \rb{0.1172} & \rb{0.0219} & \rb{0.1485} & \rb{0.0348} & \rb{0.1267} & \rb{0.0241} \\
  & \rb{MorphFader} & \rb{0.2812} & \rb{0.1200} & \rb{0.2625} & \rb{0.1087} & \rb{0.1924} & \rb{0.0587} \\
  & FreeMorph & \underline{0.0907} & \underline{0.0137} & 0.1265 & 0.0263 & \underline{0.1226} & \underline{0.0238} \\
  & FlowMorph & 0.1166 & 0.0204 & \underline{0.1238} & \underline{0.0217} & 0.1549 & 0.0367 \\
  & Ours & \textbf{0.0664} & \textbf{0.0066} & \textbf{0.0934} & \textbf{0.0133} & \textbf{0.0968} & \textbf{0.0134} \\
\midrule
\multirow{5}{*}{Tempo}
  & \rb{Naive Crossfade} & \rb{0.1182} & \rb{0.0222} & \rb{0.1489} & \rb{0.0348} & \rb{0.1272} & \underline{\rb{0.0243}} \\
  & \rb{MorphFader} & \rb{0.2829} & \rb{0.1220} & \rb{0.2659} & \rb{0.1117} & \rb{0.1930} & \rb{0.0591} \\
  & FreeMorph & \underline{0.0935} & \underline{0.0144} & 0.1281 & 0.0267 & \underline{0.1242} & 0.0244 \\
  & FlowMorph & 0.1172 & 0.0206 & \underline{0.1240} & \underline{0.0217} & 0.1545 & 0.0365 \\
  & Ours & \textbf{0.0673} & \textbf{0.0067} & \textbf{0.0954} & \textbf{0.0139} & \textbf{0.0976} & \textbf{0.0136} \\
\midrule
\multirow{5}{*}{None}
  & \rb{Naive Crossfade} & \rb{0.1255} & \rb{0.0246} & \rb{0.1723} & \rb{0.0453} & \rb{0.1278} & \underline{\rb{0.0243}} \\
  & \rb{MorphFader} & \rb{0.2833} & \rb{0.1210} & \rb{0.2807} & \rb{0.1252} & \rb{0.1933} & \rb{0.0590} \\
  & FreeMorph & \underline{0.1063} & \underline{0.0181} & 0.1541 & 0.0372 & \underline{0.1255} & 0.0248 \\
  & FlowMorph & 0.1143 & 0.0197 & \underline{0.1261} & \underline{0.0225} & 0.1527 & 0.0354 \\
  & Ours & \textbf{0.0701} & \textbf{0.0074} & \textbf{0.1038} & \textbf{0.0172} & \textbf{0.0978} & \textbf{0.0138} \\
\bottomrule
\end{tabular}
\end{table*}

\paragraph{Semantic editing.} We report FAD with MusicFM embeddings for quality, the L2-normalized Chroma distance for structural alignment, and directional CLAP score for edit alignment.


\begin{table}[t]
\centering
\caption{FAD, Chroma$_{\text{L2}}$, and CLAP directional similarity across methods. FAD (lower is better); CLAP cosine is similarity to the target prompt (higher is better). \textbf{Bold}: best; \underline{underline}: second best. For Chroma distances: \textbf{Bold} has the highest change; \underline{underline} has the lowest change.}
\BlankLine
\label{tab:sem_results}
\begin{tabular}{lccc}
\toprule
Configuration & FAD\textsubscript{musicfm}$\downarrow$ & Chroma\textsubscript{L2}$\uparrow \downarrow$ & CLAP\textsubscript{laion}$\uparrow$ \\
\midrule
SDEdit ($t_0{=}0.8$) & \textbf{150.9620} & \textbf{1.4461} & 0.0636 \\
RF-Inversion ($\eta{=}0.4$) & 171.1623 & 1.3993 & \textbf{0.1137} \\
\midrule
FreeMorph (Tempo \& Beat) & 184.3211 & \underline{0.8317} & 0.1034 \\
FreeMorph (Tempo) & 186.0725 & 0.8336 & 0.1037 \\
FreeMorph (None) & 193.2654 & 0.8357 & 0.1061 \\
\midrule
FlowMorph (Tempo \& Beat) & 227.4422 & 0.9751 & 0.0699 \\
FlowMorph (Tempo) & 229.4218 & 0.9757 & 0.0710 \\
FlowMorph (None) & 234.5856 & 0.9796 & 0.0727 \\
\midrule
Ours (Tempo \& Beat) & \underline{167.4406} & 1.0968 & 0.1082 \\
Ours (Tempo) & 168.2825 & 1.0998 & 0.1076 \\
Ours (None) & 171.1934 & 1.1095 & \underline{0.1099} \\
\bottomrule
\end{tabular}
\end{table}

\paragraph{Additional Morphing FAD results.} We also compute the FAD$_\text{mean}$, the FAD mean between all morph points and an internal human music dataset for each method using the MusicFM embedding as a backbone. 

\begin{table}[t]
\centering
\caption{FAD$_{\text{mean}}$ (mean over the intermediate morph sequence; lower is better) for the MusicFM embedding backbone, grouped by alignment condition with the three morphing methods compared within each. Best method within each condition in \textbf{bold}, second best \underline{underlined}.}

\BlankLine

\label{tab:morph_fad_mean_musicfm}
\begin{tabular}{ccc}
\toprule
Alignment & Method & MusicFM \\
\midrule
\multirow{3}{*}{Tempo \& Beat}
 & FreeMorph & \underline{178.3410} \\
 & FlowMorph & 216.9040 \\
 & Ours      & \textbf{159.0383} \\
\midrule
\multirow{3}{*}{Tempo}
 & FreeMorph & \underline{179.6549} \\
 & FlowMorph & 217.4598 \\
 & Ours      & \textbf{159.3640} \\
\midrule
\multirow{3}{*}{None}
 & FreeMorph & \underline{185.1685} \\
 & FlowMorph & 218.8247 \\
 & Ours      & \textbf{160.3493} \\
\bottomrule
\end{tabular}
\end{table}

\end{document}